\documentclass[
twocolumn,
groupedaddress,
amsmath,amssymb,
aps,
prl,
]{revtex4-2}

\usepackage{physics}
\usepackage{graphicx}
\usepackage{dcolumn}
\usepackage{bm}
\usepackage[breaklinks=true,colorlinks,citecolor=blue,linkcolor=blue,urlcolor=blue]{hyperref}
\usepackage{xcolor}
\usepackage{orcidlink}
\usepackage[capitalise]{cleveref}

\usepackage[caption=false]{subfig}
\newcommand{\phantomsubcaptionlabel}[1]{\refstepcounter{subfigure}\label{#1}}

\newcommand{\prlparagraph}[1]{\emph{#1.}---\ignorespaces}
\newcommand{\dket}[1]{\ket*{\tilde\phi_{#1}}}
\newcommand{\dbra}[1]{\bra*{\tilde\phi_{#1}}}
\newcommand{\tildeop}[1]{{\smash{\hat{\tilde{#1}}}\vphantom{\hat{#1}}}}
\newcommand{\ta}{\tildeop{a}}
\newcommand{\tb}{\tildeop{b}}
\newcommand{\tn}{\tildeop{n}}
\newcommand{\tN}{\tildeop{N}}

\newcommand{\tPi}{\tildeop{\Pi}}

\begin{document}

\title{Stabilization of a Dissipative Cat Qubit from Ultrastrong Light-Matter Coupling}

\author{Alberto Mercurio\,\orcidlink{0000-0001-7814-1936}}
\email{alberto.mercurio@epfl.ch}
\author{Filippo Ferrari\,\orcidlink{0009-0003-6317-0816}}
\author{Andrea Lanteri\,\orcidlink{0009-0003-5327-0637}}
\author{Lorenzo Fioroni\,\orcidlink{0009-0006-6824-2665}}
\author{Vincenzo Savona\,\orcidlink{0000-0002-8984-6584}}
\affiliation{Institute of Physics and Center for Quantum Science and Engineering,\\ École Polytechnique Fédérale de Lausanne (EPFL), Lausanne, Switzerland}

\date{\today}

\begin{abstract}
Standard dissipative cat qubits rely on strong pumps to activate a two-to-one photon exchange between a storage and a buffer mode, at a cost in hardware and heating.
We show that a two-level system, ultrastrongly coupled to both modes, provides this exchange statically through its virtual excitations: no pump is needed, only a weak resonant drive that feeds the buffer.
We derive the induced nonlinearities in closed form and find that the unwanted ones are weak when the ratio between the longitudinal and the transverse coupling is close to the one that maximizes the exchange.
In this regime, the bit-flip time grows exponentially with the photon number, until it is capped by the rare real excitations of the two-level system.
For a storage quality factor of $5\times10^{6}$, it exceeds two hours with ten photons at 50~mK, for dephasing times of the two-level system as short as $0.5\,\mu$s.
The scheme is platform independent and turns ultrastrong light-matter coupling into a resource for pump-free, hardware-efficient bosonic qubits.
\end{abstract}

\maketitle

\prlparagraph{Introduction} Encoding a qubit in the infinite-dimensional Hilbert space of a harmonic oscillator offers a hardware-efficient route to quantum error correction~\cite{Joshi2021Quantum}.
In cat qubits, the two logical states are close to coherent states of opposite phase, $\ket{\alpha}$ and $\ket{-\alpha}$, whose overlap vanishes exponentially with their mean photon number $|\alpha|^2$~\cite{Cochrane1999Macroscopically,Mirrahimi2014Dynamically}.
Bit flips are therefore suppressed exponentially in $|\alpha|^2$, while the rate of phase flips increases only linearly~\cite{Mirrahimi2014Dynamically,Lescanne2020Exponential, guillaud_quantum_2023, Berdou2023One, Putterman2025Preserving, Reglade2024Quantum}.
This noise bias can be exploited by a repetition code or by other tailored codes, which considerably reduces the overhead of fault tolerance~\cite{Guillaud2019Repetition,Puri2020Bias,Chamberland2022Building,Ruiz2025LDPC,Putterman2025Hardware}.

Since photon loss shrinks the coherent states toward the vacuum, the cat manifold must be continuously stabilized.
Kerr-cat qubits rely on a Hamiltonian confinement, which combines a Kerr nonlinearity with a two-photon drive~\cite{Puri2017Engineering,Grimm2020Stabilization,Frattini2024Observation,LabayMora2026Chiral}.
Dissipative cat qubits rely instead on an engineered two-photon loss, which leaves $\ket{\pm\alpha}$, and all their superpositions, invariant~\cite{Mirrahimi2014Dynamically,Leghtas2015Confining}.
This loss is obtained by coupling the storage mode, which hosts the cat, to a strongly damped buffer mode, through the three-wave interaction $g_2(\hat a^{\dagger2}\hat b+\hat a^2\hat b^\dagger)$, where $\hat a$ and $\hat b$ are the annihilation operators of the storage and of the buffer, with frequencies $\omega_a$ and $\omega_b$.
This process converts pairs of storage photons into single buffer photons, and vice versa, with amplitude $g_2$.
When the buffer loss, at rate $\kappa_b$, is fast compared to the conversion, the buffer can be adiabatically eliminated: the storage undergoes a two-photon loss at rate $\kappa_2=4g_2^2/\kappa_b$, and a resonant drive on the buffer fixes the amplitude and the phase of the cat~\cite{Leghtas2015Confining}.
This scheme has reached bit-flip times between ten and a hundred seconds~\cite{Berdou2023One,Reglade2024Quantum}, and has enabled a repetition code of cat qubits~\cite{Putterman2025Hardware}.

In most of these devices, however, the three-wave interaction is not native.
The two modes are far from the frequency matching condition $\omega_b=2\omega_a$, and the conversion is activated by a strong microwave pump at frequency $2\omega_a-\omega_b$ that modulates a nonlinear Josephson element~\cite{Lescanne2020Exponential,Berdou2023One,Reglade2024Quantum,Putterman2025Preserving}.
Besides requiring a dedicated line for each qubit, the pump shifts the mode frequencies~\cite{Reglade2024Quantum}, heats the circuit~\cite{Leghtas2015Confining,Putterman2025Hardware}, and activates unwanted processes~\cite{Lescanne2019Escape,Verney2019Structural,Putterman2025Hardware}.
The autoparametric cat qubit avoids the pump by setting $\omega_b=2\omega_a$ and using the cubic term in the expansion of the Josephson potential of a flux-biased circuit~\cite{Marquet2024Autoparametric}.

Ultrastrong light--matter coupling offers a static three-wave interaction of a different origin: the virtual excitations of a two-level system (TLS).
In the ultrastrong-coupling (USC) regime, the coupling strength $g$ between the TLS and a set of modes is a sizable fraction of their frequencies.
This regime was first reached in semiconductor heterostructures~\cite{Anappara2009Signatures,Gunter2009Subcycle}, then proposed~\cite{Bourassa2009Ultrastrong} and realized~\cite{Niemczyk2010Circuit,FornDiaz2010Observation,Yoshihara2017Superconducting} in superconducting circuits, and has been considered for quantum computing~\cite{Nataf2011Protected,Romero2012Ultrafast,Stassi2020Scalable}.
The counter-rotating terms of the interaction cannot be neglected, and the eigenstates contain virtual excitations of both light and matter~\cite{Ciuti2005Quantum,FriskKockum2019Ultrastrong,FornDiaz2019Ultrastrong,Minganti2024Phonon}.
These virtual excitations mediate processes that do not conserve the number of excitations, such as multiphoton Rabi oscillations~\cite{Garziano2015Multiphoton} or the simultaneous excitation of two atoms by a single photon~\cite{Garziano2016One,Tomonaga2025Spectral}, and they allow nonlinear optical processes with single atoms~\cite{Kockum2017Deterministic,Kockum2017Frequency,Stassi2017Quantum,Macri2022Spontaneous}.
In particular, a \emph{polar} TLS, whose two eigenstates carry different permanent dipoles, such as a flux qubit biased away from its symmetry point, coherently converts one photon of a mode into two photons of another mode at half its frequency~\cite{Moon2005Theory,Kockum2017Deterministic}.
This conversion has recently been observed between modes of a resonator ultrastrongly coupled to a flux qubit~\cite{Wang2025Strong}.

\begin{figure}[t]
    \centering
    \includegraphics{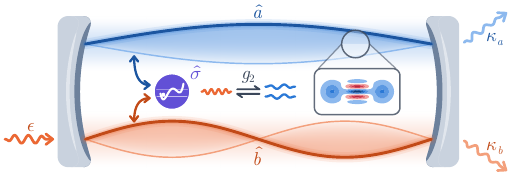}
    \caption{The proposed cat qubit. A polar two-level system (purple, $\hat\sigma$) is ultrastrongly coupled to a storage mode $\hat a$ (blue) and to a buffer mode $\hat b$ (orange) at about twice the storage frequency. Through virtual excitations of the two-level system, one buffer photon is converted into two storage photons, and vice versa, with amplitude $g_2$. The buffer is driven with amplitude $\epsilon$ and decays at rate $\kappa_b$; the storage has a small intrinsic loss rate $\kappa_a$. The resulting two-photon dissipation stabilizes a cat state in the storage.}
    \label{fig-sketch}
\end{figure}

In this Letter, we show that these virtual processes can act as the mixing element of a dissipative cat qubit (\cref{fig-sketch}).
A polar TLS, ultrastrongly coupled to both modes and detuned far above them, remains in its ground state and provides the three-wave interaction statically through virtual transitions, so that a weak drive on the buffer suffices to stabilize the cat.
The same virtual transitions, however, also generate unwanted nonlinearities, which cannot be switched off.
We find an optimal regime where the bit-flip time surpasses two hours, ultimately limited by the rare real excitations of the TLS.
Since the scheme relies only on the broken parity of the TLS, it applies to any platform in which a polar emitter can be ultrastrongly coupled to two modes.
All the numerical simulations of this work were carried out in Julia with QuantumToolbox.jl~\cite{Mercurio2025QuantumToolbox}.

\prlparagraph{Model} We consider a TLS with transition frequency $\omega_q$, coupled to the storage and to the buffer with strengths $g_a$ and $g_b$ respectively (\cref{fig-sketch}),
\begin{equation}
    \hat H=\omega_a\hat a^\dagger\hat a+\omega_b\hat b^\dagger\hat b+\frac{\omega_q}{2}\hat\sigma_z+\hat X\left(\cos\theta\,\hat\sigma_x+\sin\theta\,\hat\sigma_z\right) ,
    \label{eq:H}
\end{equation}
where $\hat X=g_a(\hat a+\hat a^\dagger)+g_b(\hat b+\hat b^\dagger)$ is the field of the two modes, and $\hat\sigma_x$ and $\hat\sigma_z$ are Pauli operators in the eigenbasis $\{\ket g,\ket e\}$ of the TLS.
\Cref{eq:H} is a two-mode generalized quantum Rabi model, including all counter-rotating terms.
The mixing angle $\theta$ measures the polarity of the TLS.
For a flux qubit, it is set by the external flux and vanishes at the symmetry point~\cite{Mooij1999Josephson,Orlando1999Superconducting}.

We denote by $\ket{n,m,\sigma}$ the bare states with $n$ storage photons, $m$ buffer photons, and the TLS in $\ket\sigma$.
For $\theta=0$, $\hat H$ conserves the parity $\hat P=e^{i\pi(\hat a^\dagger\hat a+\hat b^\dagger\hat b)}\hat\sigma_z$.
Since $\ket{0,1,g}$ and $\ket{2,0,g}$ have opposite parity, the conversion requires $\theta\neq0$~\cite{Liu2005Optical}.

We place the TLS far above both modes, $\omega_q\gg\omega_a,\,\omega_b$, so that it is only virtually excited.
The coupling $\hat V=\hat X(\cos\theta\,\hat\sigma_x+\sin\theta\,\hat\sigma_z)$ changes $n$ or $m$ by one and can flip the TLS: it converts a buffer photon into two storage photons only through virtual transitions.
For $\omega_b=2\omega_a$, the states $\ket i=\ket{0,1,g}$ and $\ket f=\ket{2,0,g}$ are degenerate, and $\hat V$ couples them at third order~\cite{Bravyi2011SchriefferWolff}.
With $V_{kl}=\bra k\hat V\ket l$ and $E^0_k$ the energy of the bare state $\ket k$, the conversion amplitude reads $\sqrt2\,g_2=\sum_{k,l}V_{fl}V_{lk}V_{ki}/[(E^0_i-E^0_l)(E^0_i-E^0_k)]$, where the sum runs over the intermediate bare states $\ket k$ and $\ket l$.
Evaluating the sum gives
\begin{equation}
    g_2=6\sin\theta\cos^2\theta\,\frac{g_a^2g_b}{\omega_q^2}\,R ,\quad
    R=\frac{\omega_q^4}{\left(\omega_q^2-\omega_a^2\right)\left(\omega_q^2-4\omega_a^2\right)} ,
    \label{eq:g2}
\end{equation}
which coincides with the result of Ref.~\cite{Kockum2017Deterministic}.
Two features of \cref{eq:g2} are central to what follows.
First, $g_2$ is proportional to the square of the transverse coupling times the longitudinal one, so that it vanishes for a nonpolar TLS and is maximal at $\sin^2\theta=1/3$.
Second, the retardation factor $R$ diverges at $\omega_q=\omega_a$ and $\omega_q=2\omega_a$, where the TLS resonantly absorbs one storage photon or the buffer photon, and tends to one for $\omega_q\gg\omega_a$, where $g_2\propto g_a^2g_b/\omega_q^2$.
A useful conversion with a far-detuned TLS therefore requires couplings that are a sizable fraction of the mode frequencies, that is, the USC regime.

\prlparagraph{Born--Oppenheimer approximation} The same virtual transitions also generate unwanted terms, at fourth and higher orders in the coupling, where perturbation theory becomes challenging.
An alternative approach is available for $\omega_q\gg\omega_a,\omega_b$.
The TLS is then much faster than the modes and adiabatically follows their field $\hat X$, remaining in its instantaneous ground state, just as the electrons of a molecule follow the nuclei in the Born--Oppenheimer (BO) approximation~\cite{Born1927Zur,Ashhab2010Qubit,SM}\nocite{Schrieffer1966Relation,Sete2015Quantum,Nathan2020Universal,Ithier2005Decoherence,Yoshihara2006Decoherence}.
In a static field $X$, the TLS Hamiltonian $(\omega_q/2)\hat\sigma_z+X(\cos\theta\,\hat\sigma_x+\sin\theta\,\hat\sigma_z)$ has the ground-state energy
\begin{equation}
    E_g(X)=-\sqrt{\frac{\omega_q^2}{4}+\omega_qX\sin\theta+X^2} .
    \label{eq:Eg}
\end{equation}
Restoring the field operator, the TLS acts on the modes as a static nonlinear potential $E_g(\hat X)$.
We expand $E_g(X)=\sum_kC_kX^k$, where the coefficients $C_k\propto\omega_q^{1-k}$ follow in closed form.
For $\omega_b\simeq2\omega_a$, the resonant terms are those that conserve the excitation number $\hat N=\hat a^\dagger\hat a+2\hat b^\dagger\hat b$, in which a buffer photon counts twice.
Normal ordering each power of $\hat X$ and keeping only these terms, $C_3\hat X^3$ gives the conversion, $C_4\hat X^4$ the Kerr shifts, and $C_5\hat X^5$ the dependence of the conversion on the photon number.
The modes are then described by
\begin{equation}
    \begin{split}
    \hat H_\mathrm{BO}={}&\tilde\omega_a\hat a^\dagger\hat a+\tilde\omega_b\hat b^\dagger\hat b+\big[\hat a^{\dagger2}g_2(\hat n)\hat b+\mathrm{h.c.}\big]\\
    &+\frac{K_a}{2}\hat a^{\dagger2}\hat a^2+\frac{K_b}{2}\hat b^{\dagger2}\hat b^2+\chi_{ab}\hat a^\dagger\hat a\,\hat b^\dagger\hat b ,
    \end{split}
    \label{eq:HBO}
\end{equation}
where $\tilde\omega_a$ and $\tilde\omega_b$ are the mode frequencies shifted by the TLS, and the conversion amplitude $g_2(n) = g_2 ( 1 - \beta n)$ depends on the number of storage photons $\hat n=\hat a^\dagger\hat a$.
The spurious terms are the self-Kerr shifts $K_a$ and $K_b$ of the two modes, their cross-Kerr shift $\chi_{ab}$, and the saturation $\beta$ of the conversion.
Higher powers of $\hat X$ add terms that are suppressed by further powers of $1/\omega_q$~\cite{SM}; we neglect them in the analysis but retain them in all the simulations below.
With $\xi=g_a/\omega_q$ and $s=\sin\theta$, the conversion is $g_2=6s(1-s^2)\,g_b\,\xi^2$, the static limit $R\to1$ of \cref{eq:g2}, and the spurious terms are
\begin{equation}
    \frac{K_a}{g_2}=\frac{2(1-5s^2)}{s}\,\frac{g_a}{g_b}\,\xi ,\qquad
    \beta=\frac{20}{3}\left(3-7s^2\right)\xi^2 ,
    \label{eq:ratios}
\end{equation}
while $K_b=(g_b/g_a)^4K_a$ and $\chi_{ab}=2(g_b/g_a)^2K_a$.

\Cref{eq:ratios} tells where to operate the device.
The Kerr shifts vanish on the \emph{Kerr-free line} $\sin^2\theta=1/5$ and the $g_2$ saturation on the \emph{saturation-free line} $\sin^2\theta=3/7$.
No polarity removes both, but the two lines enclose that of the maximal conversion, $\sin^2\theta=1/3$, and between them the conversion remains close to its maximum.
The TLS frequency, however, requires a compromise.
Increasing it suppresses the spurious terms relative to the conversion, but also weakens the conversion itself, $g_2\propto1/\omega_q^2$, which must still dominate the intrinsic photon loss of the storage.
A stronger coupling relaxes this compromise: at fixed $\xi$, it increases $g_2$ linearly without changing the relative weight of the spurious terms.

\prlparagraph{Block basis} So far, $\hat N$ is conserved only because we dropped the terms that change it.
We now keep all the terms of $\hat H$, and change the basis instead.
We look for a unitary $\hat T$ such that, in the \emph{block basis} $\dket{n,m,\sigma}=\hat T\ket{n,m,\sigma}$, $\hat H$ only couples states with the same $N=n+2m$ and the same $\sigma$, and thus splits into independent blocks,
\begin{equation}
    \hat T^\dagger\hat H\hat T=\bigoplus_{N,\sigma}\hat H_{N,\sigma} ,\qquad
    \hat H_{2,g}=\begin{pmatrix}E_{2,0}&\sqrt2\,g_2\\\sqrt2\,g_2&E_{0,1}\end{pmatrix} ,
    \label{eq:blocks}
\end{equation}
where the block $N=2$ with the TLS in its ground state, spanned by $\dket{2,0,g}$ and $\dket{0,1,g}$, is shown as an example.
This is a Schrieffer--Wolff transformation~\cite{Bravyi2011SchriefferWolff}, which we compute numerically and to all orders in $\hat V$~\cite{DesCloizeaux1960Extension,Cederbaum1989Block}: we diagonalize $\hat H$, assign each eigenstate to the block on which its weight is largest, and take in each block the orthonormal basis closest to the bare states~\cite{Lowdin1950On,Carlson1957Orthogonalization} (see the Supplemental Material for a step-by-step example~\cite{SM}).
\Cref{eq:blocks} is exact: $\hat T$ is only a change of basis, which preserves the whole spectrum, including the states with the excited TLS.
The virtual transitions, and the conversion that they mediate, are now contained in the blocks.

The operators $\ta=\hat T\hat a\hat T^\dagger$ and $\tb=\hat T\hat b\hat T^\dagger$ act on the block basis as $\hat a$ and $\hat b$ act on the bare states.
All the states of a block have the same dressed excitation number $\tN=\ta^\dagger\ta+2\tb^\dagger\tb$, which is therefore exactly conserved,
\begin{equation}
    [\hat H,\tN]=0 .
    \label{eq:symmetry}
\end{equation}
The blocks contain the exact counterparts of the coefficients of \cref{eq:HBO}.
Their diagonal elements are the energies $E_{n,m}$, with, e.g., $\tilde\omega_a=E_{1,0}-E_{0,0}$, $\tilde\omega_b=E_{0,1}-E_{0,0}$, and $K_a=E_{2,0}-2E_{1,0}+E_{0,0}$, and the off-diagonal ones give $g_2(n)$~\cite{SM}.
From now on, we take $g_a=g_b=g$, and we tune the bare buffer frequency so that $\tilde\omega_b=2\tilde\omega_a$.

\begin{figure}[t]
    \centering
    \includegraphics{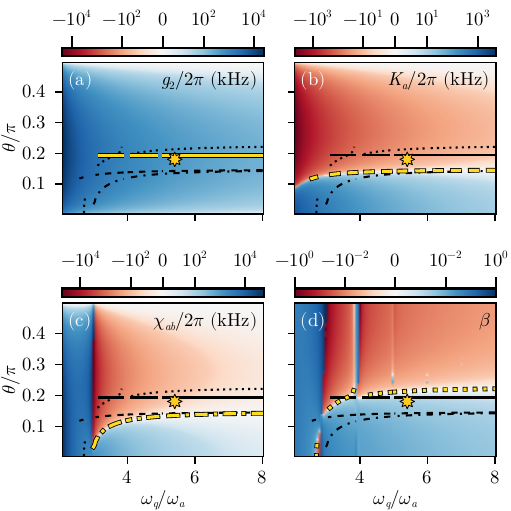}
    \caption{Parameters of $\hat H$ in the block basis [\cref{eq:blocks}] versus the TLS frequency $\omega_q$ and the mixing angle $\theta$, for $g=0.1\,\omega_a$, $\omega_a/2\pi=5$~GHz, and $\tilde\omega_b=2\tilde\omega_a$ at every point: (a) conversion amplitude $g_2$, (b) storage Kerr shift $K_a$, (c) cross-Kerr shift $\chi_{ab}$, and (d) saturation $\beta$. Lines: maximal conversion (solid), Kerr-free line $K_a=0$ (dashed), $\chi_{ab}=0$ (dash-dotted), and saturation-free line $\beta=0$ (dotted). In each panel, the line corresponding to the plotted quantity is yellow. Lines are omitted close to the multiphoton resonances~\cite{SM}. The star marks the longest bit-flip time of \cref{fig-cat-bitflip-time}.}
    \label{fig-parameters}
{\phantomsubcaptionlabel{fig-parameters-g2}}
{\phantomsubcaptionlabel{fig-parameters-kerr}}
{\phantomsubcaptionlabel{fig-parameters-cross-kerr}}
{\phantomsubcaptionlabel{fig-parameters-saturation}}

\end{figure}

\Cref{fig-parameters} shows the exact coefficients for $g=0.1\,\omega_a$ and $\omega_a/2\pi=5$~GHz.
As predicted by \cref{eq:g2}, the conversion grows as the TLS approaches the resonance $\omega_q=2\omega_a$, and it is maximal at $\sin^2\theta\simeq1/3$ for any $\omega_q$.
The Kerr-free and saturation-free lines, and the line $\chi_{ab}=0$, approach the static angles of \cref{eq:ratios} as $\omega_q$ grows.
The coefficients $\chi_{ab}$ and $\beta$, which involve blocks with $N\geq3$, also reveal the multiphoton resonances $\omega_q\simeq k\omega_a$, with $k\geq3$, where the TLS resonantly absorbs $k$ excitations of the modes and the block basis is no longer close to the bare states.
These resonances narrow quickly as $k$ increases, but the one at $k=3$ is broad, and it makes $\chi_{ab}$ and $\beta$ large for $\omega_q\lesssim3\omega_a$.
We therefore expect the longest bit-flip time between the Kerr-free and saturation-free lines, at an intermediate TLS frequency above this resonance.
In the next section we verify this expectation by including the drive and the dissipation.

\begin{figure}[t]
    \centering
    \includegraphics{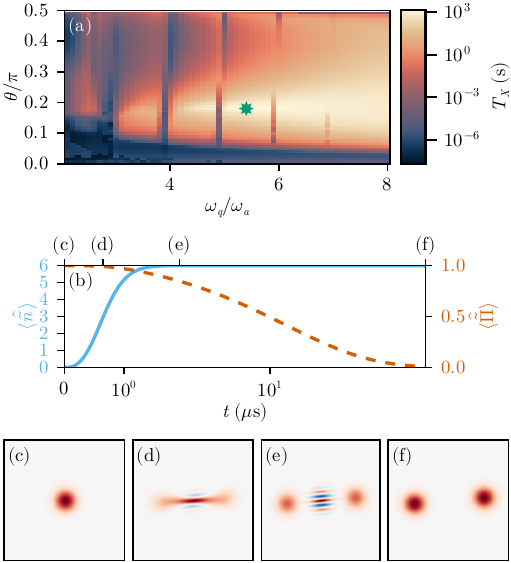}
    \caption{Stabilization of a cat with $\bar n=6$ photons, from \cref{eq:me} with the parameters of \cref{fig-parameters}, $\kappa_b=20\,g_2$, $\kappa_a/2\pi=1$~kHz, $1/\gamma_q=5~\mu$s, zero temperature, and no pure dephasing. (a) Bit-flip time $T_X$ versus $\omega_q$ and $\theta$. The star marks its maximum. (b) Photon number (solid) and photon-number parity (dashed) at the star, after the drive is switched on at $t=0$ with the system in its ground state. (c)--(f) Wigner functions of the storage, in the frame of the drive, at the times marked on the top axis of (b). The Kerr shift $K_a$ slightly tilts the lobes.}
    \label{fig-cat}
{\phantomsubcaptionlabel{fig-cat-bitflip-time}}
{\phantomsubcaptionlabel{fig-cat-evolution}}
{\phantomsubcaptionlabel{fig-cat-storage-1}}
{\phantomsubcaptionlabel{fig-cat-storage-2}}
{\phantomsubcaptionlabel{fig-cat-storage-3}}
{\phantomsubcaptionlabel{fig-cat-storage-4}}

\end{figure}

\prlparagraph{Driven-dissipative dynamics} We now drive the buffer with $\hat H_d(t)=2\epsilon\cos(\omega_dt)\,\hat Q_b$, where $\hat Q_b=\hat b+\hat b^\dagger$ and $\omega_d=2\tilde\omega_a$.
In the block basis, any operator $\hat O$ is a sum of components $\hat O^{(\Delta N,\Delta\sigma)}$ that change $\tN$ by $\Delta N$ and the TLS label by $\Delta\sigma=0,\pm1$.
In the frame of the drive, defined by the unitary $\hat R(t)=e^{i\omega_d\tN t/2}$, $\hat H$ only acquires the shift $-\omega_d\tN/2$, since it conserves $\tN$ [cf. \cref{eq:symmetry}], while each $\hat O^{(\Delta N,\Delta\sigma)}$ acquires the phase $e^{i\Delta N\omega_dt/2}$.
Since the drive is weak, $\epsilon\ll\omega_a$, we only keep the components of $\hat Q_b$ that it drives resonantly, $(\mp2,0)$.
This rotating-wave approximation (RWA) on the drive is our first approximation, and gives
\begin{equation}
    \hat H_\mathrm{rot}=\hat H-\frac{\omega_d}{2}\tN+\epsilon\left(\hat Q_b^{(-2,0)}+\hat Q_b^{(2,0)}\right) .
    \label{eq:Hrot}
\end{equation}

The storage, the buffer, and the TLS are coupled to independent environments, $i=a,b,q$, through $\hat Q_a=\hat a+\hat a^\dagger$, $\hat Q_b$, and $\hat Q_q=\cos\theta\,\hat\sigma_x+\sin\theta\,\hat\sigma_z$.
In the USC regime, the quantum jumps are not the loss of bare photons, but transitions between states that include the virtual excitations~\cite{Beaudoin2011Dissipation,Settineri2018Dissipation,Mercurio2022Regimes}, here those of the block basis.
We start from the Bloch--Redfield equation~\cite{Breuer2007Theory}, valid for a weak coupling to Markovian environments, and sort the transitions $\dket{n,m,\sigma}\to\dket{n',m',\sigma'}$ into groups $(\Delta N,\Delta\sigma)$, with $\Delta N=n'+2m'-n-2m$.
Each transition releases the energy $\omega_{\Delta N,\Delta\sigma}+\delta$: the sum of a frequency common to its group, $\omega_{\Delta N,\Delta\sigma}=-\Delta N\,\tilde\omega_a-\Delta\sigma\,\tilde\omega_q$, with $\tilde\omega_q$ the TLS frequency shifted by the modes, and of a small deviation $\delta$, due, e.g., to the Kerr shifts.
Our second and last approximation, the partial secular approximation~\cite{Cattaneo2019Local}, keeps the interference between transitions of the same group, but neglects that between different groups, whose frequencies differ by much more than all the rates.
This gives~\cite{SM}
\begin{gather}
    \dot{\hat\rho}=-i\big[\hat H_\mathrm{rot},\hat\rho\big]+\!\!\sum_{i,\Delta N,\Delta\sigma}\!\!\mathcal D\big[\hat L_i^{(\Delta N,\Delta\sigma)}\big]\hat\rho+\frac{\gamma_\varphi}2\mathcal D\big[\hat Q_q^{(0,0)}\big]\hat\rho ,\nonumber\\
    \hat L_i^{(\Delta N,\Delta\sigma)}=\sum_\delta\sqrt{\Gamma_i(\omega_{\Delta N,\Delta\sigma}+\delta)}\;\hat Q_i^{(\Delta N,\Delta\sigma)}(\delta) ,
    \label{eq:me}
\end{gather}
where $\mathcal D[\hat L]\hat\rho=\hat L\hat\rho\hat L^\dagger-\{\hat L^\dagger\hat L,\hat\rho\}/2$, and $\hat Q_i^{(\Delta N,\Delta\sigma)}(\delta)$ collects the transitions of the group with deviation $\delta$.
The rate at frequency $\omega$ is $\Gamma_i(\omega)=J_i(\omega)[1+n_T(\omega)]$ for $\omega>0$ (emission) and $J_i(|\omega|)\,n_T(|\omega|)$ for $\omega<0$ (absorption), with $n_T$ the thermal occupation at temperature $T$.
The spectral densities $J_i$ are ohmic, with a Purcell filter on the buffer~\cite{SM}, and normalized so that the bare storage, buffer, and TLS decay at rates $\kappa_a$, $\kappa_b$, and $\gamma_q\cos^2\theta$.
The last term is the pure dephasing due to the low-frequency noise of the TLS bias, which only acts on the group $(0,0)$ and makes the coherence of the uncoupled TLS decay at rate $\gamma_\varphi\sin^2\theta$.
In the USC regime, the modes inherit a small part of this dephasing~\cite{Beaudoin2011Dissipation,Mercurio2023Pure,SM}.
To leading order, $\hat L_a^{(-1,0)}\simeq\sqrt{\kappa_a}\,\ta$ and $\hat L_b^{(-2,0)}\simeq\sqrt{\kappa_b}\,\tb$, and \cref{eq:me} reduces to the standard model of a dissipative cat~\cite{Leghtas2015Confining}, with the spurious terms of \cref{eq:HBO}.
We simulate the full \cref{eq:me}, which we benchmarked against the full time-dependent model, without our two approximations, by diagonalizing its Floquet propagator over one period of the drive as in Ref.~\cite{Mercurio2026Floquet}, finding excellent agreement~\cite{SM}.

\prlparagraph{Cat stabilization} We take $\kappa_b=20\,g_2$, which keeps the buffer in the adiabatic regime~\cite{Ferrari2026Bit, Ferrari2026Erasure}.
We adjust $\epsilon$ so that the steady state contains $\bar n=\langle\tn\rangle$ storage photons, with $\tn=\ta^\dagger\ta$, and define the bit-flip time $T_X$ as the inverse of the Liouvillian gap of \cref{eq:me} in the sector that is odd under the photon-number parity $\tPi=(-1)^{\tn}$, like the population imbalance between the two lobes.

\Cref{fig-cat-bitflip-time} shows $T_X$ for $\bar n=6$.
It collapses for $\theta\to0$, where the conversion vanishes, and at the multiphoton resonances $\omega_q\simeq k\omega_a$, which appear as narrow vertical stripes.
Elsewhere, it confirms the expectation drawn from the Hamiltonian alone.
The bit-flip time is longest on a ridge at nearly constant polarity, between the Kerr-free and $g_2$-saturation free lines of \cref{fig-parameters} and close to the maximal conversion.
Along the ridge, a TLS closer to the modes gives a faster conversion, which better protects the cat against photon loss, but also larger spurious terms.
The best compromise is $\omega_q\simeq5.4\,\omega_a$ and $\theta\simeq0.18\,\pi$ (star in \cref{fig-parameters,fig-cat-bitflip-time}), where $T_X\simeq1.3\times10^3$~s, more than twenty minutes.
The maximum is broad in $\omega_q$, as long as the resonances are avoided.
\Cref{fig-cat-evolution} shows the evolution at the star after the drive is switched on.
The photon number reaches $\bar n$ in about $2~\mu$s.
The parity is conserved by the two-photon processes and decays only through the loss of single photons, in a time $1/(2\kappa_a\bar n)\simeq13~\mu$s.
The storage, initially in its ground state (\cref{fig-cat-storage-1}), thus first becomes squeezed (\cref{fig-cat-storage-2}), then evolves into an even cat state, with its interference fringes (\cref{fig-cat-storage-3}), and finally into a mixture of $\ket\alpha$ and $\ket{-\alpha}$ (\cref{fig-cat-storage-4}), where the phase information is lost but each lobe survives for the much longer time $T_X$.

\begin{figure}[t]
    \centering
    \includegraphics{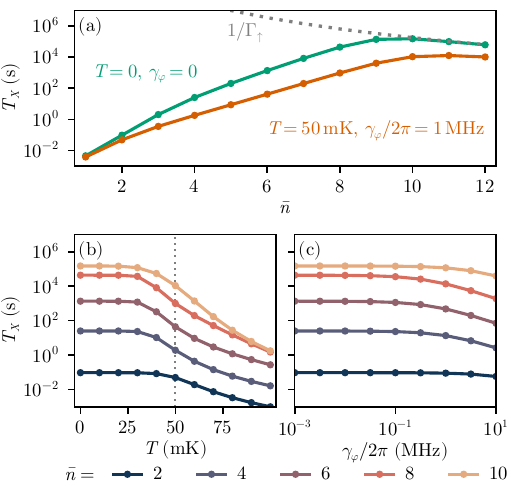}
    \caption{Bit-flip time $T_X$ close to the optimal point of \cref{fig-cat-bitflip-time} ($\omega_q=5.5\,\omega_a$, $\theta\simeq0.18\,\pi$), with the other parameters of \cref{fig-cat}. (a) $T_X$ versus the photon number $\bar n$, at zero temperature without pure dephasing (green), and with all the environments at $T=50$~mK and $\gamma_\varphi/2\pi=1$~MHz (orange). Dotted line: $1/\Gamma_\uparrow$ for the green curve, with $\Gamma_\uparrow\simeq p_e\gamma_q\cos^2\theta$ the rate at which the TLS is excited and $p_e$ its excited population in the steady state. (b) $T_X$ versus the temperature of the environments, without pure dephasing. The dotted line marks $50$~mK. (c) $T_X$ versus the pure-dephasing rate $\gamma_\varphi$ of the TLS, at zero temperature.}
    \label{fig-scaling}
{\phantomsubcaptionlabel{fig-scaling-n}}
{\phantomsubcaptionlabel{fig-scaling-temperature}}
{\phantomsubcaptionlabel{fig-scaling-dephasing}}

\end{figure}

Finally, \cref{fig-scaling} shows how $T_X$ depends on the size of the cat and on the noise, close to the optimal point of \cref{fig-cat-bitflip-time}.
At zero temperature and without pure dephasing, $T_X$ first grows exponentially with $\bar n$, as expected for a dissipative cat, but it reaches a maximum at $\bar n\simeq10$ (green curve in \cref{fig-scaling-n}).
This limit is set by the \emph{real} excitations of the TLS.
Even at zero temperature, the TLS can absorb $k$ storage photons, if their energy $k\tilde\omega_a$ exceeds $\tilde\omega_q$ (here, $k=6$), and release the excess energy into its environment.
This purely dissipative process is described by the jump operators $\hat L_i^{(-k,1)}$ of \cref{eq:me} (see Refs.~\cite{Boissonneault2009Dispersive,Connolly2025Full,Dai2026Characterization} for related processes in driven superconducting qubits).
It is visible only because the jump operators include the virtual excitations: the standard dissipators $\mathcal D[\ta]$, $\mathcal D[\tb]$, and $\mathcal D[\tildeop{\sigma}_-]$ would miss it.
While the TLS is excited, its energy in the field of the modes is $E_e(X)=-E_g(X)$, so that all the terms that it induces change sign, including the shift of the storage frequency.
This detunes the storage from the drive by $\delta_a=4\cos^2\theta\,g^2/\omega_q$, much more than the rate, of order $\kappa_2\bar n$, at which the cat is stabilized, and the encoded bit is lost (see End Matter).
The bit-flip rate $1/T_X$ is therefore at least the rate $\Gamma_\uparrow$ at which the TLS is excited.
We obtain it from the excited population $p_e$ of the TLS in the steady state, where $\dot p_e=\Gamma_\uparrow(1-p_e)-\gamma_q\cos^2\theta\,p_e=0$.
This rate is very small, but it grows as $\bar n^k$, and $T_X$ follows $1/\Gamma_\uparrow$ for large cats (dotted line in \cref{fig-scaling-n}).
Temperature and pure dephasing shorten $T_X$, as expected (\cref{fig-scaling-temperature,fig-scaling-dephasing}).
Nevertheless, at $50$~mK and with $\gamma_\varphi/2\pi=1$~MHz, that is, with a TLS that loses its coherence in $0.5~\mu$s, $T_X$ still grows exponentially and reaches $10^4$~s, exceeding two hours, with ten photons (orange curve in \cref{fig-scaling-n}).
This demonstrates that the protection is robust against thermal and dephasing noise.

\prlparagraph{Conclusions} A polar TLS, ultrastrongly coupled to two modes and detuned far above them, provides the three-wave mixing of a dissipative cat qubit statically, with only a weak drive on the buffer.
The spurious nonlinearities that it induces, derived in closed form, are weak in a window of polarities around that of the maximal conversion.
There, the bit-flip time grows exponentially with the photon number, up to hours even with a warm and strongly dephasing TLS, until it is capped by the real excitations of the TLS, which a higher TLS frequency suppresses.
In this work, we did not consider the higher energy levels of the emitter, nor the $1/f$ spectrum of its dephasing noise, which are typical of superconducting circuits.
The scheme, however, is general: it only requires a polar emitter ultrastrongly coupled to two modes, and it can therefore be applied to any platform that offers these ingredients, even outside superconducting circuits.

\begin{acknowledgments}
\prlparagraph{Acknowledgments} We acknowledge useful discussions with Alexander Grimm and Fabrizio Minganti.
A.M., F.F., L.F. and V.S.\@ acknowledge support from the Swiss National Science Foundation through Projects No. 200020\_215172, 200021-227992, and 20QU-1\_215928, and as a part of NCCR SPIN (grant number 225153).
A.M. acknowledges the Swiss Quantum Initiative (SQI) of the Swiss Academy of Sciences (SCNAT) through the 2024 Quantum Voucher Model for the Grant/Ruling 24\_1084.
Large language models (LLMs), including GPT-6.2 Sol (OpenAI) and Claude Opus 5.5 (Anthropic), were employed to assist with code development, figure preparation, and proofreading of the manuscript.
The original ideas and the mathematical derivations behind the results are the authors' own.
All the material was reviewed by the authors, who take full responsibility for the content of this work.
\end{acknowledgments}

\bibliography{biblio}

\newpage

\onecolumngrid
\vspace{1em}
\begin{center}
    \textbf{\large End Matter}
\end{center}
\vspace{1em}
\twocolumngrid
\postdisplaypenalty=10000

\prlparagraph{Excitation of the TLS by the dissipation} We derive the rate $\Gamma_\uparrow$ at which the TLS is excited at zero temperature, and show that it limits the bit-flip time.
The Hamiltonian $\hat H_\mathrm{rot}$ conserves the TLS label, because the virtual excitations are already contained in the states of the block basis.
The label changes only through the jump operators $\hat L_i^{(\Delta N,\pm1)}$ of \cref{eq:me}.
The transitions of the group $(\Delta N,1)$ release the energy $-\Delta N\,\tilde\omega_a-\tilde\omega_q$, up to the small deviation $\delta$.
At zero temperature, this energy must be positive, because the environments can only absorb it.
The energy that excites the TLS is therefore taken from the photons, and $\Delta N=-k$, with $k>\tilde\omega_q/\tilde\omega_a$.
The smallest such $k$ dominates, because each additional photon costs one more power of the coupling.
Since the buffer is almost empty, the photons come from the storage, and the main process is $\dket{n,0,g}\to\dket{n-k,0,e}$, with the excess energy released mostly into the environment of the TLS.
Unlike the multiphoton resonances, it does not require any frequency matching.
The jump operators that excite the TLS and that make it decay are thus
\begin{equation}
    \hat L_\uparrow\simeq\sqrt\mu\,\ta^k\,\tildeop{\sigma}_+ ,\qquad
    \hat L_\downarrow\simeq\sqrt{\gamma_q}\cos\theta\,\tildeop{\sigma}_- ,
    \label{eq:Lupdown}
\end{equation}
i.e., $\hat L_q^{(-k,1)}$ and $\hat L_q^{(0,-1)}$, with $\tildeop{\sigma}_\pm=\hat T\hat\sigma_\pm\hat T^\dagger$ and $\mu=\Gamma_q(k\tilde\omega_a-\tilde\omega_q)\,|\dbra{0,0,e}\hat Q_q\dket{k,0,g}|^2/k!$.

\prlparagraph{Detuning of the excited state} The loss of the $k$ photons is harmless by itself, because the coherent states are eigenstates of $\ta$.
The bit is lost because the TLS is left in its excited state, where $E_e(X)=-E_g(X)$ and all the coefficients $C_k$ of the BO expansion change sign.
In particular, the term $C_2\hat X^2$, with $C_2=-\cos^2\theta/\omega_q$, shifts the storage frequency by $2C_2g^2$ if the TLS is in its ground state, and by $-2C_2g^2$ if it is excited.
The difference is
\begin{equation}
    \delta_a=-4C_2g^2=\frac{4\cos^2\theta\,g^2}{\omega_q} .
    \label{eq:deltaa}
\end{equation}
Since $\delta_a\gg\kappa_2\bar n$, the cat is no longer stabilized, and it rotates in phase space at the angular frequency $\delta_a$.
Since $\delta_a/(\gamma_q\cos^2\theta)=4g^2/(\omega_q\gamma_q)\gg1$, it makes many turns before the TLS decays, and the memory of the initial lobe is lost.

\prlparagraph{Effect on the bit-flip time} No term of \cref{eq:me} creates coherences between the two TLS states, so that $\hat\rho=\hat\rho_g\otimes\ket g\!\bra g+\hat\rho_e\otimes\ket e\!\bra e$.
The Hamiltonian $\hat H_\mathrm{rot}$ and the jump operators with $\Delta\sigma=0$ act separately on $\hat\rho_g$ and $\hat\rho_e$, and we collect them in two Liouvillians, $\mathcal L_g$ and $\mathcal L_e$.
The two blocks are connected by
\begin{equation}
\begin{split}
    \mathcal D[\hat L_\uparrow]\hat\rho={}&\mu\,\ta^k\hat\rho_g\,\ta^{\dagger k}\otimes\ket e\!\bra e\\
    &-\frac\mu2\big\{\ta^{\dagger k}\ta^k,\hat\rho_g\big\}\otimes\ket g\!\bra g ,\\
    \mathcal D[\hat L_\downarrow]\hat\rho={}&\gamma_q\cos^2\theta\,\hat\rho_e\otimes\big(\ket g\!\bra g-\ket e\!\bra e\big) .
\end{split}
\label{eq:DLupdown}
\end{equation}
Collecting the terms with $\ket g\!\bra g$ and those with $\ket e\!\bra e$, we obtain
\begin{equation}
\begin{split}
    \dot{\hat\rho}_g&=\mathcal L_g\hat\rho_g-\frac\mu2\big\{\ta^{\dagger k}\ta^k,\hat\rho_g\big\}+\gamma_q\cos^2\theta\,\hat\rho_e ,\\
    \dot{\hat\rho}_e&=\mathcal L_e\hat\rho_e+\mu\,\ta^k\hat\rho_g\,\ta^{\dagger k}-\gamma_q\cos^2\theta\,\hat\rho_e .
\end{split}
\label{eq:rhoge}
\end{equation}
The Liouvillian $\mathcal L_g$ is that of a standard dissipative cat, which keeps the storage in the two lobes, with populations $p_+$ and $p_-$.
Since $\ta\ket{\pm\alpha}=\pm\alpha\ket{\pm\alpha}$, with $|\alpha|^2\simeq\bar n$, both lobes are excited at the rate $\Gamma_\uparrow=\mu\,\bar n^k$.
The Liouvillian $\mathcal L_e$, instead, contains the rotation at the frequency $\delta_a$, so that the state that returns to $\hat\rho_g$ is distributed equally between the two lobes.
Both Liouvillians conserve the trace, and \cref{eq:rhoge} give, with $p_e=\mathrm{Tr}\,\hat\rho_e$,
\begin{equation}
\begin{split}
    \dot p_e&=\Gamma_\uparrow\left(p_++p_-\right)-\gamma_q\cos^2\theta\,p_e ,\\
    \dot p_\pm&=-\Gamma_\uparrow\,p_\pm+\frac{\gamma_q\cos^2\theta}2\,p_e ,
\end{split}
\label{eq:populations}
\end{equation}
where $p_++p_-=1-p_e$.
The excited population quickly reaches its stationary value, with $\gamma_q\cos^2\theta\,p_e=\Gamma_\uparrow(p_++p_-)\simeq\Gamma_\uparrow$, from which we compute $\Gamma_\uparrow$ in the simulations.
Inserting it in the second equation,
\begin{equation}
    \dot p_\pm=-\frac{\Gamma_\uparrow}2\left(p_\pm-p_\mp\right) .
    \label{eq:lobes}
\end{equation}
Both lobes relax to the population $1/2$, and the encoded bit, $p_+-p_-$, decays at the same rate $\Gamma_\uparrow$ at which the TLS is excited.
The ordinary bit flips due to the single-photon loss, contained in $\mathcal L_g$, add to this rate.
They decrease exponentially with $\bar n$ and dominate for small cats.
For large cats, $\Gamma_\uparrow\propto\bar n^k$ takes over, and $T_X$ follows $1/\Gamma_\uparrow$, the dotted line of \cref{fig-scaling-n}.

We remark that this saturation of the bit-flip time is different in nature from the one studied in Ref.~\cite{Ferrari2026Bit} and observed in Ref.~\cite{Reglade2024Quantum}, which is due to the breakdown of the adiabatic approximation, combined with non-negligible nonlinearities.
It is closer to the one observed in Ref.~\cite{Lescanne2020Exponential}, where the thermal excitations of an ancillary transmon detune the storage.
Here, however, the TLS is excited by the photons of the cat itself, even at zero temperature, so that this mechanism becomes important only at large photon numbers.
It nevertheless allows obtaining $T_X$ of order $10^4$ seconds, even in the presence of pure dephasing and thermal populations.

\end{document}


\title{Supplemental Material for\\``Stabilization of a Dissipative Cat Qubit from Ultrastrong Light-Matter Coupling''}

\author{Alberto Mercurio\,\orcidlink{0000-0001-7814-1936}}
\email{alberto.mercurio@epfl.ch}
\author{Filippo Ferrari\,\orcidlink{0009-0003-6317-0816}}
\author{Andrea Lanteri\,\orcidlink{0009-0003-5327-0637}}
\author{Lorenzo Fioroni\,\orcidlink{0009-0006-6824-2665}}
\author{Vincenzo Savona\,\orcidlink{0000-0002-8984-6584}}
\affiliation{Institute of Physics and Center for Quantum Science and Engineering,\\ École Polytechnique Fédérale de Lausanne (EPFL), Lausanne, Switzerland}

\date{\today}

\maketitle

The numbers of equations and figures without the prefix S refer to the main text.

\section{Block diagonalization of the Hamiltonian}
\label{sm:block}

In this section, we construct the unitary $\hat T$ that brings $\hat H$ to the block-diagonal form of Eq.~\eqref{main-eq:blocks} of the main text.
For simplicity, we construct it step by step for five of the lowest bare states,
\begin{equation}
    \big\{\ket{0,0,g},\;\ket{1,0,g},\;\ket{2,0,g},\;\ket{0,1,g},\;\ket{0,0,e}\big\} ,
    \label{eq:S-five}
\end{equation}
which we number from 1 to 5.
The procedure is the same for the full Hilbert space, where we carry it out numerically.
Five states are enough to generate a conversion, but its actual value also depends on all the others.

We set $s=\sin\theta$ and $c=\cos\theta$, and measure the energies from $-\omega_q/2$.
Restricted to these states, the Hamiltonian~\eqref{main-eq:H} of the main text is
\begin{equation}
    \hat H=\renewcommand{\arraystretch}{1.25}\left(\begin{array}{c|c|cc|c}
    0&-sg_a&0&-sg_b&0\\\hline
    -sg_a&\omega_a&-\sqrt2\,sg_a&0&cg_a\\\hline
    0&-\sqrt2\,sg_a&2\omega_a&0&0\\
    -sg_b&0&0&\omega_b&cg_b\\\hline
    0&cg_a&0&cg_b&\omega_q
    \end{array}\right) .
    \label{eq:S-Hbare}
\end{equation}
The lines divide the states into blocks with the same excitation number $N=n+2m$ and the same TLS state $\sigma$, here $(N,\sigma)=(0,g)$, $(1,g)$, $(2,g)$, and $(0,e)$.
Without coupling, $N$ and $\sigma$ are conserved.
For $\omega_b\simeq2\omega_a$, the states of the same block are nearly degenerate, whereas different blocks are far from each other in energy.
The coupling only connects states of different blocks, so that it always acts off resonance.
In particular, the element between $\ket{2,0,g}$ and $\ket{0,1,g}$, which would be the conversion, is zero.
The conversion is produced by sequences of virtual transitions, such as $\ket{0,1,g}\to\ket{0,0,e}\to\ket{1,0,g}\to\ket{2,0,g}$.

We now diagonalize $\hat H$.
Let $\hat U$ be the unitary whose columns are the eigenstates $\ket{\psi_j}$ in the bare basis, $U_{ij}=\braket{i}{\psi_j}$,
\begin{equation}
    \hat U^\dagger\hat H\hat U=\mathrm{diag}\big(E_1,E_2,E_+,E_-,E_5\big) ,\qquad
    \hat U=\renewcommand{\arraystretch}{1.25}\left(\begin{array}{c|c|cc|c}
    U_{11}&\vv{12}&\vv{1+}&\vv{1-}&\vv{15}\\\hline
    \vv{21}&U_{22}&\vv{2+}&\vv{2-}&\vv{25}\\\hline
    \vv{31}&\vv{32}&U_{3+}&U_{3-}&\vv{35}\\
    \vv{41}&\vv{42}&U_{4+}&U_{4-}&\vv{45}\\\hline
    \vv{51}&\vv{52}&\vv{5+}&\vv{5-}&U_{55}
    \end{array}\right) .
    \label{eq:S-U}
\end{equation}
The elements outside the blocks, in gray and lowercase, are the amplitudes of the virtual excitations.
They are small, because the coupling between different blocks is off resonance.
The first, second, and fifth eigenstates are alone in their blocks, and they are mostly bare states, $|U_{11}|\simeq|U_{22}|\simeq|U_{55}|\simeq1$.
The two eigenstates of the block $(2,g)$, instead, are hybridized.
At resonance, the conversion mixes the two degenerate states completely, $\ket{\psi_\pm}\simeq(\ket{2,0,g}\pm\ket{0,1,g})/\sqrt2$, and the corresponding block of $\hat U$ is
\begin{equation}
    A=\begin{pmatrix}U_{3+}&U_{3-}\\U_{4+}&U_{4-}\end{pmatrix}\simeq\frac1{\sqrt2}\begin{pmatrix}1&1\\1&-1\end{pmatrix} .
    \label{eq:S-A}
\end{equation}

In the eigenbasis, the Hamiltonian is diagonal, and it no longer tells which states are hybridized with each other, and how strongly.
This information is not lost, but it is contained in the eigenvalues and in the eigenvectors together.
In the block $(2,g)$, the hybridization splits the two degenerate levels by $E_+-E_-=2\sqrt2\,g_2$, where the factor $\sqrt2$ comes from $\hat a^{\dagger2}\ket0=\sqrt2\ket2$.
In general, however, the spectrum is not sufficient, and the eigenvectors provide the missing information.

We first group the eigenstates into the blocks.
The weight of $\ket{\psi_j}$ on a block is the sum of $|U_{ij}|^2$ over the rows $i$ of that block.
For example, the weights of $\ket{\psi_+}$, obtained from the third column of $\hat U$, are
\begin{equation}
    w_{0,g}=|\vv{1+}|^2 ,\qquad w_{1,g}=|\vv{2+}|^2 ,\qquad w_{2,g}=|U_{3+}|^2+|U_{4+}|^2 ,\qquad w_{0,e}=|\vv{5+}|^2 ,
    \label{eq:S-weights}
\end{equation}
and their sum is one.
We assign each eigenstate to the block on which its weight is largest, so that each block receives as many eigenstates as it has bare states.
The weight on all the other blocks is the \emph{leakage} of the eigenstate.
For $\ket{\psi_\pm}$, it is
\begin{equation}
    \eta_{\pm\pm}=1-|U_{3\pm}|^2-|U_{4\pm}|^2=|\vv{1\pm}|^2+|\vv{2\pm}|^2+|\vv{5\pm}|^2 .
    \label{eq:S-leakage}
\end{equation}
The leakage is not an error.
It is the weight of the virtual excitations, and it will be included in the new basis.
For the parameters of Fig.~\ref{main-fig-scaling} of the main text, it is at most $0.07$ for $N\le10$ and $0.12$ for $N\le20$, so that the grouping is unambiguous.
It becomes large only at the multiphoton resonances $\omega_q\simeq k\omega_a$, and the lines of Fig.~\ref{main-fig-parameters} of the main text are omitted where it exceeds $0.1$ for any block $(N,g)$ with $N\le10$.

We now undo the hybridization inside each block, to go back from the eigenstates to states that can be labeled as the bare ones.
We follow L\"owdin's symmetric orthogonalization~\cite{Lowdin1950On,Carlson1957Orthogonalization}, which replaces a set of nonorthogonal vectors with the closest orthonormal one.
Here, the vectors are the columns of $A$, which are not orthonormal because of the leakage,
\begin{equation}
    A^\dagger A=1-\begin{pmatrix}\eta_{++}&\eta_{+-}\\\eta_{+-}^*&\eta_{--}\end{pmatrix} ,\qquad
    \eta_{+-}=\vvc{1+}\vv{1-}+\vvc{2+}\vv{2-}+\vvc{5+}\vv{5-} .
    \label{eq:S-gram}
\end{equation}
They are replaced by the columns of $W=A(A^\dagger A)^{-1/2}$, the unitary matrix closest to $A$.
In a block with a single state, $W$ is just a phase, e.g., $W_{11}=U_{11}/|U_{11}|$.
Collecting the matrices $W$ of all the blocks in a single block-diagonal unitary $\hat W$, we define
\begin{equation}
    \hat T=\hat U\hat W^\dagger ,\qquad\text{with}\qquad
    \hat W=\renewcommand{\arraystretch}{1.25}\left(\begin{array}{c|c|cc|c}
    W_{11}&0&0&0&0\\\hline
    0&W_{22}&0&0&0\\\hline
    0&0&W_{3+}&W_{3-}&0\\
    0&0&W_{4+}&W_{4-}&0\\\hline
    0&0&0&0&W_{55}
    \end{array}\right) .
    \label{eq:S-T}
\end{equation}
The matrix $\hat T$ is not block diagonal: outside the blocks, its elements are small but nonzero, as those of $\hat U$.
Inside the blocks, instead, it is close to the identity, since $AW^\dagger=(AA^\dagger)^{1/2}\simeq1$.
What becomes block diagonal is the Hamiltonian,
\begin{equation}
    \hat T^\dagger\hat H\hat T=\hat W\,\mathrm{diag}\big(E_1,E_2,E_+,E_-,E_5\big)\,\hat W^\dagger=\renewcommand{\arraystretch}{1.25}\left(\begin{array}{c|c|cc|c}
    E_{0,0}&0&0&0&0\\\hline
    0&E_{1,0}&0&0&0\\\hline
    0&0&E_{2,0}&\sqrt2\,g_2&0\\
    0&0&\sqrt2\,g_2&E_{0,1}&0\\\hline
    0&0&0&0&E_{0,0}+\tilde\omega_q
    \end{array}\right) ,
    \label{eq:S-Hblock}
\end{equation}
because both $\hat W$ and the matrix of the eigenvalues are.
As in the main text, $E_{n,m}$ are the diagonal elements with the TLS in its ground state, while $\tilde\omega_q$ is the TLS frequency shifted by the modes.
With respect to Eq.~\eqref{eq:S-Hbare}, the couplings between different blocks have disappeared, and the conversion has appeared inside the block $(2,g)$.
At resonance, $E_{2,0}=E_{0,1}=(E_++E_-)/2$ and $\sqrt2\,g_2=(E_+-E_-)/2$, in agreement with the splitting found above.

Equation~\eqref{eq:S-Hblock} is not an approximation.
The matrix $\hat T$ is unitary, because it is the product of two unitary matrices, so that the Hamiltonian has only been written in another basis, the block basis $\dket{n,m,\sigma}=\hat T\ket{n,m,\sigma}$.
In this basis, the excitation number $\tN=\hat T\hat N\hat T^\dagger$ is $\mathrm{diag}(0,1,2,2,0)$, and it commutes with $\hat H$.
This procedure is standard: it is the Schrieffer--Wolff transformation~\cite{Schrieffer1966Relation,Bravyi2011SchriefferWolff} to all orders in $\hat V$~\cite{Cederbaum1989Block}, and perturbative results, such as Eq.~\eqref{main-eq:g2} of the main text, are its lowest orders.

The conserved quantities $\tN$ and $\sigma$ follow from our choice of the blocks, which is dictated by the resonance $\omega_b\simeq2\omega_a$.
The same procedure describes other processes, with different blocks and thus a different $\hat T$.
For example, for $\omega_q\simeq k\omega_a$ the states $\ket{0,0,e}$ and $\ket{k,0,g}$ are also nearly degenerate.
By placing them in the same block, one obtains the effective coupling that exchanges $k$ photons with the TLS~\cite{Garziano2015Multiphoton}.

\section{Born--Oppenheimer approximation}
\label{sm:bo}

In this section, we derive the Hamiltonian $\hat H_\mathrm{BO}$ of Eq.~\eqref{main-eq:HBO} of the main text and its coefficients.
We first replace the field operator $\hat X$ with a classical static field $X$.
In the basis $\{\ket e,\ket g\}$, the Hamiltonian of the TLS alone is then the $2\times2$ matrix
\begin{equation}
    \hat H_\mathrm{TLS}(X)=\frac{\omega_q}{2}\hat\sigma_z+X\left(\cos\theta\,\hat\sigma_x+\sin\theta\,\hat\sigma_z\right)=
    \begin{pmatrix}
        \omega_q/2+X\sin\theta & X\cos\theta\\
        X\cos\theta & -\omega_q/2-X\sin\theta
    \end{pmatrix} ,
    \label{eq:S-HTLS}
\end{equation}
and its two eigenvalues depend on $X$,
\begin{equation}
    E_e(X)=-E_g(X)=\sqrt{\left(\frac{\omega_q}{2}+X\sin\theta\right)^2+X^2\cos^2\theta}=\sqrt{\frac{\omega_q^2}{4}+\omega_qX\sin\theta+X^2} .
    \label{eq:S-eigenvalues}
\end{equation}
For $\omega_q\gg\omega_a,\omega_b$, the field of the modes varies slowly compared with the TLS, which remains in its instantaneous ground state, with the energy $E_g(X)$ of Eq.~\eqref{main-eq:Eg} of the main text.
We expand this energy in powers of the field, $E_g(X)=\sum_kC_kX^k$.
With $s=\sin\theta$ and $c=\cos\theta$, the coefficients are $C_0=-\omega_q/2$ and
\begin{equation}
\begin{gathered}
    C_1=-s ,\qquad C_2=-\frac{c^2}{\omega_q} ,\qquad C_3=\frac{2sc^2}{\omega_q^2} ,\qquad C_4=\frac{c^2(1-5s^2)}{\omega_q^3} ,\\
    C_5=\frac{2sc^2(7s^2-3)}{\omega_q^4} ,\qquad C_6=-\frac{2c^2(21s^4-14s^2+1)}{\omega_q^5} .
\end{gathered}
\label{eq:S-Ck}
\end{equation}

We now restore the field operator, $X\to\hat X=g_a(\hat a+\hat a^\dagger)+g_b(\hat b+\hat b^\dagger)$, and write each power of $\hat X$ in normal order.
Since $\omega_b\simeq2\omega_a$, we only keep the resonant terms, i.e., those that conserve $\hat N=\hat a^\dagger\hat a+2\hat b^\dagger\hat b$.
They come from the following parts of the powers of the two fields,
\begin{equation}
\begin{gathered}
    (\hat a+\hat a^\dagger)^2\supset2\hat a^\dagger\hat a+1 ,\qquad
    (\hat a+\hat a^\dagger)^4\supset6\hat a^{\dagger2}\hat a^2+12\hat a^\dagger\hat a+3 ,\qquad
    (\hat a+\hat a^\dagger)^6\supset20\hat a^{\dagger3}\hat a^3 ,\\
    (\hat a+\hat a^\dagger)^2\supset\hat a^{\dagger2} ,\qquad
    (\hat a+\hat a^\dagger)^4\supset\hat a^{\dagger2}\left(4\hat a^\dagger\hat a+6\right) ,\qquad
    (\hat b+\hat b^\dagger)^3\supset3\left(\hat b^\dagger\hat b+1\right)\hat b ,
\end{gathered}
\label{eq:S-normalorder}
\end{equation}
where $\hat A\supset\hat B$ means that the expansion of $\hat A$ contains the terms $\hat B$.
The first line, which also holds for $\hat b$, conserves the number of photons in each mode, whereas the second line creates two storage photons or destroys one buffer photon.
Table~\ref{tab:S-bo} collects the resulting terms, which give $\hat H_\mathrm{BO}$ with the coefficients
\begin{equation}
\begin{gathered}
    g_2=\frac{6sc^2g_a^2g_b}{\omega_q^2} ,\qquad
    K_a=\frac{12c^2(1-5s^2)\,g_a^4}{\omega_q^3} ,\qquad
    K_b=\frac{g_b^4}{g_a^4}\,K_a ,\qquad
    \chi_{ab}=\frac{2g_b^2}{g_a^2}\,K_a ,\\
    \beta=\frac{20}{3}\left(3-7s^2\right)\frac{g_a^2}{\omega_q^2} ,\qquad
    D=-\frac{240c^2(21s^4-14s^2+1)\,g_a^6}{\omega_q^5} .
\end{gathered}
\label{eq:S-coeffs}
\end{equation}
The conversion is the static limit $R\to1$ of Eq.~\eqref{main-eq:g2} of the main text, and dividing by it gives Eq.~\eqref{main-eq:ratios}, with $\xi=g_a/\omega_q$.
We only give the leading order of each coefficient, because the normal ordering of the higher powers of $\hat X$ adds corrections that are smaller by a factor of order $(g_a/\omega_q)^2$ or $(g_b/\omega_q)^2$.
The dispersion $D$ makes the storage Kerr shift grow from $K_a$ to $K_a+D(n-1)$ with $n$ photons.
It is of order $\xi^2K_a$, and we omit it in Eq.~\eqref{main-eq:HBO}, together with the other terms of $C_6\hat X^6$ and all the higher orders.

\begin{table}[h]
\caption{$\hat N$-conserving terms of $E_g(\hat X)$, for general $g_a$ and $g_b$. For each operator, we give the lowest power of $\hat X$ that generates it. Of the terms of $C_6\hat X^6$, only the dispersion of the storage is shown.}
\label{tab:S-bo}
\begin{ruledtabular}
\begin{tabular}{llll}
order & operator & coefficient & effect\\
\hline
$C_2\hat X^2$ & $\hat a^\dagger\hat a$, $\hat b^\dagger\hat b$ & $2C_2g_a^2$, $2C_2g_b^2$ & frequency shifts, $\tilde\omega_a-\omega_a$, $\tilde\omega_b-\omega_b$\\
$C_3\hat X^3$ & $\hat a^{\dagger2}\hat b+\mathrm{h.c.}$ & $3C_3g_a^2g_b$ & conversion, $g_2$\\
$C_4\hat X^4$ & $\hat a^{\dagger2}\hat a^2$, $\hat b^{\dagger2}\hat b^2$, $\hat a^\dagger\hat a\,\hat b^\dagger\hat b$ & $6C_4g_a^4$, $6C_4g_b^4$, $24C_4g_a^2g_b^2$ & Kerr shifts, $K_a/2$, $K_b/2$, $\chi_{ab}$\\
$C_5\hat X^5$ & $\hat a^{\dagger2}\hat a^\dagger\hat a\,\hat b+\mathrm{h.c.}$ & $20C_5g_a^4g_b$ & saturation, $-\beta g_2$\\
 & $\hat a^{\dagger2}\hat b^\dagger\hat b\,\hat b+\mathrm{h.c.}$ & $30C_5g_a^2g_b^3$ & buffer saturation, negligible for $\hat b^\dagger\hat b\simeq0$\\
$C_6\hat X^6$ & $\hat a^{\dagger3}\hat a^3$ & $20C_6g_a^6$ & dispersion, $D/6$\\
\end{tabular}
\end{ruledtabular}
\end{table}

These coefficients have exact counterparts in the blocks of Sec.~\ref{sm:block}, which are those shown in Fig.~\ref{main-fig-parameters} of the main text.
With the energies $E_{n,m}=\dbra{n,m,g}\hat H\dket{n,m,g}$, they are
\begin{equation}
\begin{gathered}
    \tilde\omega_a=E_{1,0}-E_{0,0} ,\qquad\tilde\omega_b=E_{0,1}-E_{0,0} ,\\
    K_a=E_{2,0}-2E_{1,0}+E_{0,0} ,\qquad K_b=E_{0,2}-2E_{0,1}+E_{0,0} ,\qquad\chi_{ab}=E_{1,1}-E_{1,0}-E_{0,1}+E_{0,0} ,\\
    g_2(n)=\frac{\dbra{n+2,0,g}\hat H\dket{n,1,g}}{\sqrt{(n+1)(n+2)}} ,\qquad g_2=g_2(0) ,\qquad
    \beta=\frac18\left[1-\frac{g_2(8)}{g_2}\right] ,
\end{gathered}
\label{eq:S-extract}
\end{equation}
where the square root removes the bosonic enhancement, and $\beta$ is defined from the mean slope of $g_2(n)$ up to $n=8$, because the exact $g_2(n)$ is not exactly linear in $n$.
The BO approximation neglects the retardation of the TLS, i.e., corrections of relative order $(\omega_a/\omega_q)^2$ and $(\omega_b/\omega_q)^2$, such as the factor $R$ of Eq.~\eqref{main-eq:g2}.
For this reason, the lines of Fig.~\ref{main-fig-parameters} approach the static angles of Eq.~\eqref{main-eq:ratios} only for large $\omega_q$.

\section{Drive and dissipation}
\label{sm:dissipation}

We derive the master equation~\eqref{main-eq:me} of the main text.
Besides the weak coupling to Markovian environments, we make two approximations: the RWA on the drive and the partial secular approximation on the dissipator.
No approximation is made on the coupling between the TLS and the modes.
Section~\ref{sm:full} tests both approximations against the full time-dependent dynamics.

\subsection{Frame of the drive}

Any operator is the sum of the parts that change the excitation number $\tN$ by $\Delta N$ and the TLS label by $\Delta\sigma$ ($\Delta\sigma=1$ for $g\to e$, $\Delta\sigma=-1$ for $e\to g$, and $\Delta\sigma=0$ if the label does not change),
\begin{equation}
    \hat O=\sum_{\Delta N,\Delta\sigma}\hat O^{(\Delta N,\Delta\sigma)} ,\qquad
    \hat O^{(\Delta N,\Delta\sigma)}=\sum_{N,\sigma}\tP_{N+\Delta N,\sigma+\Delta\sigma}\,\hat O\,\tP_{N,\sigma} ,\qquad
    \tP_{N,\sigma}=\sum_{n+2m=N}\dket{n,m,\sigma}\!\dbra{n,m,\sigma} ,
    \label{eq:S-parts}
\end{equation}
where $\tP_{N,\sigma}$ is the projector on the block $(N,\sigma)$ of Sec.~\ref{sm:block}.
In the frame defined by the unitary $\hat R(t)=e^{i\omega_d\tN t/2}$, $\hat H$ is unchanged, because it commutes with $\tN$, while $\hat O^{(\Delta N,\Delta\sigma)}$ acquires the phase $e^{i\Delta N\omega_dt/2}$.
With the drive $\hat H_d(t)=2\epsilon\cos(\omega_dt)\,\hat Q_b$, the Hamiltonian in this frame is
\begin{equation}
    \hat R\big(\hat H+\hat H_d\big)\hat R^\dagger+i\,\frac{d\hat R}{dt}\hat R^\dagger=\hat H-\frac{\omega_d}{2}\tN+\epsilon\sum_{\Delta N,\Delta\sigma}\left[e^{i(\Delta N+2)\omega_dt/2}+e^{i(\Delta N-2)\omega_dt/2}\right]\hat Q_b^{(\Delta N,\Delta\sigma)} .
    \label{eq:S-drive}
\end{equation}
Since $\omega_d/2=\tilde\omega_a$, the blocks with the same TLS label are nearly degenerate in $\hat H-\omega_d\tN/2$, while those with different labels are separated by the TLS frequency $\tilde\omega_q$.
The resonant terms of the drive are therefore the static ones that do not flip the TLS, $\hat Q_b^{(-2,0)}$ and $\hat Q_b^{(2,0)}$, which are kept in Eq.~\eqref{main-eq:Hrot} of the main text.
The others are detuned by multiples of $\tilde\omega_a$, or by $|\tilde\omega_q-j\tilde\omega_a|$, with $j$ an integer, if they flip the TLS.
They only give shifts of order $\epsilon^2$ divided by these detunings, which are negligible away from the multiphoton resonances.
The same RWA cannot be made in the bare basis, where it would also remove the terms of $\hat V$ that give the conversion.

\subsection{Derivation of the master equation in the block basis}

The storage, the buffer, and the TLS are coupled to three independent environments, $i=a,b,q$, each of them a set of harmonic modes $\hat c_{i,\ell}$ with frequencies $\nu_{i,\ell}$,
\begin{equation}
\begin{gathered}
    \hat H_\mathrm{tot}(t)=\hat H+\hat H_d(t)+\sum_{i=a,b,q}\sum_\ell\nu_{i,\ell}\,\hat c_{i,\ell}^\dagger\hat c_{i,\ell}+\hat Q_a\hat B_a+\hat Q_b\hat B_b+\hat Q_q\hat B_q ,\\
    \hat Q_a=\hat a+\hat a^\dagger ,\qquad\hat Q_b=\hat b+\hat b^\dagger ,\qquad\hat Q_q=\cos\theta\,\hat\sigma_x+\sin\theta\,\hat\sigma_z ,\qquad
    \hat B_i=\sum_\ell\lambda_{i,\ell}\big(\hat c_{i,\ell}+\hat c_{i,\ell}^\dagger\big) .
\end{gathered}
\label{eq:S-Htot}
\end{equation}
Each environment enters only through its temperature $T$ and its spectral density, $J_i(\omega)=2\pi\sum_\ell\lambda_{i,\ell}^2\,\delta(\omega-\nu_{i,\ell})$ for $\omega>0$, which we take ohmic,
\begin{equation}
    J_a(\omega)=\kappa_a\frac{\omega}{\omega_a} ,\qquad
    J_b(\omega)=\kappa_b\frac{\omega}{\omega_b}\,\frac{(\kappa_f/2)^2}{(\omega-\tilde\omega_b)^2+(\kappa_f/2)^2} ,\qquad
    J_q(\omega)=\gamma_q\frac{\omega}{\omega_q} .
    \label{eq:S-J}
\end{equation}
The Lorentzian in $J_b$ describes a Purcell filter of linewidth $\kappa_f=10\,\kappa_b$, which prevents the storage from decaying through the line of the buffer~\cite{Sete2015Quantum}.
Without the coupling $\hat V$, the storage, the buffer, and the TLS decay at the rates $\kappa_a$, $\kappa_b$, and $\gamma_q|\bra g\hat Q_q\ket e|^2=\gamma_q\cos^2\theta$.

We follow the standard derivation of Ref.~\cite{Breuer2007Theory}.
The conversion and the drive are slow compared with the correlation time of the environments, so that they do not affect the dissipation, and we add them back at the end.
We thus use the interaction picture with respect to the environments and to the diagonal part of $\hat H$ in the block basis, $\hat H_0=\sum_{n,m,\sigma}E_{n,m,\sigma}\dket{n,m,\sigma}\!\dbra{n,m,\sigma}$, where $E_{n,m,g}=E_{n,m}$ in the notation of the main text.
We group the matrix elements of $\hat Q_i$ by the energy $\omega$ that they release into the environment, or absorb from it if $\omega<0$,
\begin{equation}
    \hat Q_i(t)=e^{i\hat H_0t}\hat Q_i\,e^{-i\hat H_0t}=\sum_\omega e^{-i\omega t}\,\hat Q_i(\omega) ,\qquad
    \hat Q_i(\omega)=\!\!\sum_{E_{n,m,\sigma}-E_{n'\!,m'\!,\sigma'}=\omega}\!\!\dket{n',m',\sigma'}\!\dbra{n',m',\sigma'}\hat Q_i\dket{n,m,\sigma}\!\dbra{n,m,\sigma} .
    \label{eq:S-Qomega}
\end{equation}
The rate of these transitions, for a unit matrix element, is the Fourier transform of the correlation function of the environment,
\begin{equation}
    \Gamma_i(\omega)=\int_{-\infty}^\infty\!d\tau\,e^{i\omega\tau}\,\big\langle\hat B_i(\tau)\hat B_i(0)\big\rangle=
    \begin{cases}
    J_i(\omega)\left[1+n_T(\omega)\right] & \text{for }\omega>0\text{ (emission)},\\
    J_i(|\omega|)\,n_T(|\omega|) & \text{for }\omega<0\text{ (absorption)},
    \end{cases}
    \qquad n_T(\omega)=\frac1{e^{\hbar\omega/k_BT}-1} .
    \label{eq:S-correlation}
\end{equation}
The two expressions have the same limit for $\omega\to0$, and the absorption is impossible at $T=0$.
The Born--Markov approximation gives the Bloch--Redfield equation for the density matrix $\hat\rho_\mathrm{I}$ of the system,
\begin{equation}
    \dot{\hat\rho}_\mathrm{I}=\frac12\sum_i\sum_{\omega,\omega'}\Gamma_i(\omega)\,e^{i(\omega'-\omega)t}\left[\hat Q_i(\omega)\hat\rho_\mathrm{I}\hat Q_i^\dagger(\omega')-\hat Q_i^\dagger(\omega')\hat Q_i(\omega)\hat\rho_\mathrm{I}\right]+\mathrm{h.c.} ,
    \label{eq:S-redfield}
\end{equation}
where we neglect the Lamb shift, which only renormalizes the frequencies.

We now use the block structure of $\hat H$.
Since $\tilde\omega_b=2\tilde\omega_a$, the blocks are equally spaced, and the states of a block have nearly the same energy,
\begin{equation}
    E_{n,m,\sigma}=E_{0,0,\sigma}+N\tilde\omega_a+\delta_{n,m,\sigma} ,\qquad N=n+2m ,\qquad E_{0,0,e}-E_{0,0,g}=\tilde\omega_q .
    \label{eq:S-energies}
\end{equation}
The deviation $\delta_{n,m,\sigma}$, in the megahertz range, contains the nonlinear shifts and, for $\sigma=e$, the change of the mode frequencies when the TLS is excited.
A transition of the group $(\Delta N,\Delta\sigma)$ thus releases the energy
\begin{equation}
    \omega=\omega_{\Delta N,\Delta\sigma}+\delta ,\qquad
    \omega_{\Delta N,\Delta\sigma}=-\Delta N\,\tilde\omega_a-\Delta\sigma\,\tilde\omega_q ,\qquad
    \delta=\delta_{n,m,\sigma}-\delta_{n'\!,m'\!,\sigma'} .
    \label{eq:S-frequency}
\end{equation}
The first term is common to the whole group, e.g., $\tilde\omega_a$ for the loss of a storage photon, $(-1,0)$, and only the small deviation $\delta$ depends on the single transition.
We therefore write $\hat Q_i(\omega)=\hat Q_i^{(\Delta N,\Delta\sigma)}(\delta)$, so that $\hat Q_i^{(\Delta N,\Delta\sigma)}=\sum_\delta\hat Q_i^{(\Delta N,\Delta\sigma)}(\delta)$, where the sum runs over all the transitions of the group, i.e., those with $n'+2m'=n+2m+\Delta N$ and $\sigma'=\sigma+\Delta\sigma$.
Equation~\eqref{eq:S-redfield} becomes
\begin{equation}
\begin{split}
    \dot{\hat\rho}_\mathrm{I}=\frac12\sum_i\sum_{\substack{\Delta N,\Delta\sigma\\\Delta N'\!,\Delta\sigma'}}\underbrace{e^{i(\omega_{\Delta N'\!,\Delta\sigma'}-\omega_{\Delta N,\Delta\sigma})t}}_\text{fast}\;\sum_{\delta,\delta'}\;&\underbrace{e^{i(\delta'-\delta)t}}_\text{slow}\;\Gamma_i(\omega_{\Delta N,\Delta\sigma}+\delta)\Big[\hat Q_i^{(\Delta N,\Delta\sigma)}(\delta)\,\hat\rho_\mathrm{I}\,\hat Q_i^{(\Delta N'\!,\Delta\sigma')\dagger}(\delta')\\
    &-\hat Q_i^{(\Delta N'\!,\Delta\sigma')\dagger}(\delta')\,\hat Q_i^{(\Delta N,\Delta\sigma)}(\delta)\,\hat\rho_\mathrm{I}\Big]+\mathrm{h.c.}
\end{split}
\label{eq:S-phases}
\end{equation}
The first phase oscillates at gigahertz frequencies, unless the two groups are the same, and the corresponding terms average to zero.
The second one oscillates at megahertz frequencies, comparable with the rates, and it must be kept.
The \emph{partial secular approximation}~\cite{Cattaneo2019Local} thus keeps only the terms with $(\Delta N',\Delta\sigma')=(\Delta N,\Delta\sigma)$, but all the $\delta$ and $\delta'$.
The full secular approximation, which also imposes $\delta=\delta'$, would destroy the coherence between different Fock states, and with it the cat.

Since $\Gamma_i$ varies little within a group, we can replace it with $\sqrt{\Gamma_i(\omega_{\Delta N,\Delta\sigma}+\delta)\,\Gamma_i(\omega_{\Delta N,\Delta\sigma}+\delta')}$~\cite{Nathan2020Universal}, and the sums over $\delta$ and $\delta'$ factorize.
Going back to the Schr\"odinger picture and to the frame of the drive, where the phases cancel, and adding the conversion and the drive, we obtain Eq.~\eqref{main-eq:me} of the main text without its last term,
\begin{equation}
    \dot{\hat\rho}=-i\big[\hat H_\mathrm{rot},\hat\rho\big]+\sum_i\sum_{\Delta N,\Delta\sigma}\mathcal D\Big[\hat L_i^{(\Delta N,\Delta\sigma)}\Big]\hat\rho ,\qquad
    \hat L_i^{(\Delta N,\Delta\sigma)}=\sum_\delta\sqrt{\Gamma_i(\omega_{\Delta N,\Delta\sigma}+\delta)}\;\hat Q_i^{(\Delta N,\Delta\sigma)}(\delta) .
    \label{eq:S-jump}
\end{equation}
In the simulations of the main text, we keep the blocks with $N\leq5(\bar n+1)$ and up to four buffer photons, where $\bar n$ is the photon number of the cat, rounded up to an integer.

\subsection{Pure dephasing}

We consider two sources of pure dephasing.
The first one is already included in Eq.~\eqref{eq:S-jump}, through the diagonal elements of the operators $\hat Q_i$ in the block basis, which belong to the group $(0,0)$ and release no energy.
Their rate $\Gamma_i(0)$ is small and proportional to the temperature, e.g., $\Gamma_q(0)=\gamma_qk_BT/\hbar\omega_q$ for the TLS.
The second one, which dominates, is the slow fluctuation $\zeta(t)$ of the bias of the TLS, e.g., of the external flux in a flux or fluxonium qubit, typically with a $1/f$ spectrum~\cite{Ithier2005Decoherence,Yoshihara2006Decoherence}.
It adds the term $\zeta(t)\,\hat Q_q$ to the Hamiltonian, which has the same form as the coupling $\hat Q_q\hat B_q$ of Eq.~\eqref{eq:S-Htot}, with a classical noise in place of $\hat B_q$.
The derivation above thus still holds, with the spectrum of the noise in place of $\Gamma_q(\omega)$.
We take this spectrum constant, equal to $\gamma_\varphi/2$, at the megahertz frequencies of the group $(0,0)$, and negligible at the gigahertz frequencies of the other groups.
This gives the last term of Eq.~\eqref{main-eq:me},
\begin{equation}
    \frac{\gamma_\varphi}2\,\mathcal D\big[\hat Q_q^{(0,0)}\big]\hat\rho .
    \label{eq:S-dephasing}
\end{equation}
For an uncoupled TLS, $\hat Q_q^{(0,0)}=\sin\theta\,\hat\sigma_z$, and the coherence between $\ket g$ and $\ket e$ decays at the rate $\gamma_\varphi\sin^2\theta$.

The storage inherits a small part of this dephasing.
Since the modes couple to the TLS through $\hat X\hat Q_q$, the noise is equivalent to a fluctuation of their field, $\hat X\to\hat X+\zeta$.
In the BO approximation, the term $C_3\hat X^3$ of the TLS energy then gives $3C_3\hat X^2\zeta$, where $\hat X^2$ contains $2g_a^2\,\hat n$.
The storage frequency thus fluctuates by $6C_3g_a^2\,\zeta=12\sin\theta\cos^2\theta\,\xi^2\,\zeta$, which gives the dephasing
\begin{equation}
    \frac{\gamma_\varphi}2\left(12\sin\theta\cos^2\theta\,\xi^2\right)^2\mathcal D[\tn]\hat\rho=72\sin^2\theta\cos^4\theta\,\xi^4\,\gamma_\varphi\,\mathcal D[\tn]\hat\rho .
    \label{eq:S-inherited}
\end{equation}

\section{Comparison with the full time-dependent dynamics}
\label{sm:full}

We test Eq.~\eqref{main-eq:me} of the main text against a \emph{full model}, which does not use the block basis.
Besides the weak coupling to Markovian environments, it makes neither of the two approximations of Sec.~\ref{sm:dissipation}.
The drive $\hat H_d(t)=2\epsilon\cos(\omega_dt)\,\hat Q_b$ is kept entirely, in the laboratory frame.
The dissipation is described by the generalized master equation of Ref.~\cite{Settineri2018Dissipation}, in the eigenbasis of $\hat H$ and with the environments of Sec.~\ref{sm:dissipation}.
Unlike Eq.~\eqref{main-eq:me}, it keeps the interference between transitions of different groups $(\Delta N,\Delta\sigma)$.
We keep the eigenstates $\ket{\psi_j}$ of $\hat H$ with the same energy cutoff as the blocks of Eq.~\eqref{main-eq:me} and with the TLS mostly in its ground state, since its real excitations are negligible for the small cats considered here.

The Liouvillian $\mathcal L(t)$ of the full model, $\dot{\hat\rho}=\mathcal L(t)\hat\rho$, is periodic with the period $T_d=2\pi/\omega_d$ of the drive, and it cannot be made time independent.
We therefore study the dynamics through the spectrum of the Floquet propagator~\cite{Mercurio2026Floquet}, which maps the state over one period,
\begin{equation}
    \hat\rho\big((k+1)T_d\big)=\mathcal P\,\hat\rho\big(kT_d\big) ,\qquad
    \mathcal P=\mathcal T\exp\!\left[\int_0^{T_d}\!dt\,\mathcal L(t)\right] ,
    \label{eq:S-floquet}
\end{equation}
where $\mathcal T$ denotes the time ordering.
We build $\mathcal P$ column by column, by propagating each $\ket{\psi_i}\!\bra{\psi_j}$ over one period.
Its eigenvalues are the factors by which the corresponding modes of $\hat\rho$ are multiplied in each period, and the periodic steady state is its eigenvector with eigenvalue $1$.

In the frame of the drive of Sec.~\ref{sm:dissipation}, the cat is at rest.
Since $\hat R(T_d)=e^{i\pi\tN}=(-1)^{\tn}=\tPi$, the photon-number parity of the main text, in the laboratory frame the storage turns by $\pi$ in each period, and $\mathcal P$ exchanges the two lobes of the cat.
The mode that decays at the bit-flip rate, which is odd under $\tPi$, thus has the eigenvalue $-e^{-T_d/T_X}$, and we obtain $T_X$ from the eigenvalue of $\mathcal P$ closest to $-1$.
The steady state, instead, is even under $\tPi$, and at the times $kT_d$ it is the same in the two frames.
We compare the steady states of the two models through the reduced states of the storage in its bare Fock basis, $\hat\rho_a$ and $\hat\rho_a'$, which include the virtual photons, and their fidelity $\mathcal F=\mathrm{Tr}\sqrt{\sqrt{\hat\rho_a}\,\hat\rho_a'\sqrt{\hat\rho_a}}$.

\begin{figure}[t]
    \centering
    \includegraphics{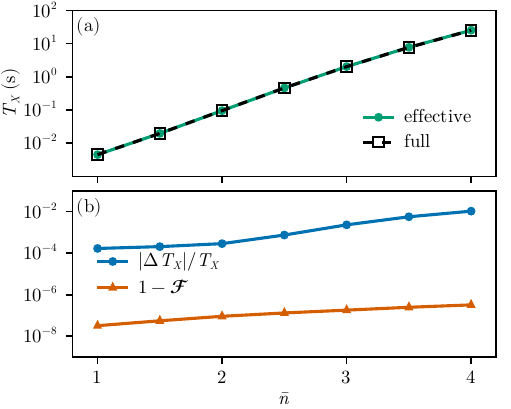}
    \caption{Comparison between Eq.~\eqref{main-eq:me} of the main text (effective) and the full model (full), for the parameters of Fig.~\ref{main-fig-scaling} of the main text at zero temperature and without pure dephasing. (a) Bit-flip time $T_X$ versus the photon number $\bar n$. (b) Relative deviation $|\Delta T_X|/T_X$ between the two bit-flip times, and infidelity $1-\mathcal F$ between the two steady states of the storage.}
    \label{fig:S-full}
\end{figure}

Figure~\ref{fig:S-full} shows the comparison for the parameters of Fig.~\ref{main-fig-scaling} of the main text, at zero temperature and without pure dephasing, with the same drive amplitude $\epsilon$ in the two models.
The bit-flip times agree over almost four orders of magnitude, with a relative deviation that grows with $\bar n$ and reaches $10^{-2}$ at $\bar n=4$.
The steady states of the storage are practically identical, with $1-\mathcal F<10^{-6}$.
This confirms the two approximations of Eq.~\eqref{main-eq:me}, as well as the description of the dissipation in the block basis.
The cost of the full model, set by the $N^2\times N^2$ matrix $\mathcal P$ for $N$ eigenstates, limits the comparison to $\bar n\le4$.

\bibliography{biblio}